\documentclass[namedreferences,hyperref,optionalrh]{spr-sola}
\usepackage{graphicx}        
\usepackage{color}           

\usepackage[T1]{fontenc}
\usepackage{longtable}
\usepackage{array}
\usepackage{makecell}

\usepackage{fancyhdr}
\usepackage{natbib}
\usepackage{hyperref}
\hypersetup{
    colorlinks=true,
    linkcolor=red,
    filecolor=magenta,      
    urlcolor=cyan,
    citecolor=blue
}

\chardef\us=`\_

\begin{document}

\begin{frontmatter}
\title{Type II and moving type IV radio bursts associated with solar flares detected by XSM on board Chandrayaan-2}

\author[addressref={aff1}]
{\inits{A.}\fnm{Abhishek}~\snm{Potdar}\footnote{This work was carried out as a final-year master's thesis by the author at USO-PRL.}}
\author[addressref=aff2,email={anshu@prl.res.in}]{\inits{A.}\fnm{Anshu}~\snm{Kumari\footnote{corresponding author}}\orcid{orcid=0000-0001-5742-9033}}
\address[id=aff1]{Fergusson College (Autonomous), Savitribai Phule Pune University, 
Fergusson College Rd, Shivajinagar, Pune - 411004, Maharashtra, India }
\address[id=aff2]{Udaipur Solar Observatory, Physical Research Laboratory, Dewali, Badi Road, Udaipur - 313001, Rajasthan, India}

\runningauthor{Potdar et al.}
\runningtitle{Type II and type IVm radio bursts and solar flares observed with Chandrayaan-2}

\begin{abstract}
    \label{abstract} 
    Solar radio bursts and associated solar flares play an important role in investigating eruptive events in the solar atmosphere. Radio bursts serve as precise indicators of electron acceleration, plasma processes, and coronal mass ejections, generally observed at low frequencies below a few hundred MHz. For the first time, we investigated the temporal correlation of radio bursts and solar flares observed by the X-ray Solar Monitor (XSM) on board Chandrayaan-2. We considered type II and moving type IV (IVm), since these are strongly associated with large-scale eruptive events. We identified 30 events of these radio bursts, of which 23 ($77\%$) were type II bursts and 7 ($23\%$) were type IVm bursts within the time range of September 2019 to November 2022. We found a strong positive Pearson correlation coefficient for both onset ($r\approx0.99$) and end time delays ($r\approx0.99$) of type II radio bursts with respect to flare onset, while for type IVm bursts, the onset time correlation coefficient was found to be ($r\approx0.99$) and ($r\approx0.94$) for end time. We found a variation in onset delays for type II radio bursts across associated B-, C-, and M-classes. In the onset analysis, we observed that small-scale flares (B-class) showed large onset delays of about $\approx{27}$ min, while strong flares (C and M) showed very short onset delays, which indicates that bursts associated with stronger energetic flares introduce rapid coronal shock formation. Type II bursts showed increasing negative delays ranging from ($\approx-12$ to $-27$ min) with increasing flare energy, indicating the more energetic flare ending very faster before flare decay. Type IVm bursts were found to be associated with C-, and M-class solar flares, showing onset delays of 11.2 min and 11.6 min, respectively, while end time delays exhibited very large variability. Additionally, we analyzed the rise time of flares associated with these radio bursts, and we found that most of the type II radio bursts, i.e., $87\%$, occurred within a +20 min window of the rise time of associated solar flares, while $86\%$ of type IVm radio bursts occurred within a +30 min window; this suggested that a $20-30$ min window can be used for detection and prediction of eruptive events associated with these solar radio bursts. The speeds of type II/IVm radio bursts and CMEs are compared. It suggests that both of them are associated with fast and wide CMEs.

\end{abstract}
\begin{keyword}
\kwd{Radio bursts}
\kwd{XSM-Chandrayaan-2}
\kwd{Coronal Shocks}
\end{keyword}

\end{frontmatter}

\section{Introduction}
     \label{sec:1} 
A solar flare is an intense explosion on the solar surface due to a magnetic reconnection event and it is observed over the entire electromagnetic spectrum. Generally, the strongest emission of solar flares can be easily observed in X-ray bands using space-based X-ray detectors. This X-ray emission is observed in flares (soft X-rays from post-flare closed magnetic loops and hard X-rays from footprints of flares) caused by the acceleration of electrons due to thermal and non-thermal processes. These solar flares are classified into A, B, C, M, X classes on the basis of their peak flux at soft X-ray energies observed by GOES \citep[see for a review,][and the references therein]{2026arXiv260322087K}. It is always observed that these solar flares are accompanied by radio emission, or specifically radio bursts.
Solar radio bursts are observed in low frequencies below a few hundred MHz, and these bursts are classified into 3 types named type I, II, and III in the 1950s based on their appearance in a radiospectrograph, temporal properties, frequency drifts, etc \citep{wild_observatioas_1950}. Type IV and V were introduced later. Again, these bursts have subtypes that exhibit complex behavior. This study concentrates on type II and moving type IV (type IVm) radio bursts. 

The type II radio bursts are observed at lower frequencies below 100 MHz, generally occurring around the peak time of a solar flare. These bursts have slow frequency drift in the radiospectrograph, and the fundamental and harmonic band splitting can be observed \citep{white_solar_2024}. The emission mechanism for type II radio bursts is considered to be as a plasma emission mechanism. The plasma emission mechanism is widely accepted for the excitation of type II and type III radio bursts, which was first explained by \citep{ginzburg_radiation_1962} and later improved by \citep{melrose_emission_1980}. In this plasma emission mechanism, electrons accelerated by magnetic reconnection processes lead to excitation of electrostatic oscillations that are also called Langmuir waves. These Langmuir waves are then converted into transverse electromagnetic waves at the fundamental frequency ($\nu_p$) and its harmonics ($2\nu_p$) \citep{white_solar_2024}.
As these waves propagate from the surface to the corona via ambient plasma, the electron density goes on decreasing, and hence the frequency drifts from higher to lower frequencies is observed in the radiospectrograph \citep{zhang_type_2018}.

Type IV bursts were first identified by \citep{boischot_caracteres_1957}; then moving type IV radio bursts were characterized by \citep{Wild1963} and further classified and interpreted by \citep{Kundu1965}. The moving type IV bursts are observed as a slow drifting continuum on the radiospectrograph. This radio continuum emission originates from energetic electrons trapped in magnetic structures that are referred to as plasmoids \citep{Kumari2022}. The emission mechanisms in the case of type IVm bursts are generally considered to be plasma emission mechanism and electron-cyclotron maser emission (ECM) for specifically moving type IV radio bursts, but it is still being debated \citep{morosan_variable_2019}. Such moving radio bursts were found to be associated with coronal mass ejections, which are magnetised plasma outflows \citep{vasanth_eruptive_2016, kumari_new_2017}. These CMEs drive the coronal shocks that help to propagate the plasma from the lower corona to the interplanetary medium. For such large-scale eruptive energetic events, the radio bursts like type II and type IVm provide a good diagnostic tool to know temporal behaviour, electron acceleration, and shock formation mechanism that help in understanding the solar and space weather conditions \citep{morosan_moving_2021}. 

In this article, we present a statistical study on the association of type II and type IVm radio bursts with solar flares observed by XSM on board Chandrayaan-2. In Section \ref{sec:2}, we present the observations and data analysis framework used for this work. Results are described in Section \ref{sec:3}. Section \ref{sec:4} contains the discussion of results, and we conclude our article in Section \ref{sec:5}.

\section{Data and Methodology} 
      \label{sec:2}      

\subsection{Observations} 
  \label{Observations}

We did multi-instrument and multi-wavelength analysis for our study using both space-based X-ray spectrometer and ground-based radio spectrographs. We used radio burst data from various ground-based radio observatories \citep{Guidice1981, NOAA_RSTN_Overview, NOAA_DataPortfolio}, which were cataloged by the National Oceanic and Atmospheric Administration-Space Weather Prediction Center (NOAA-SWPC)\footnote{\url{https://www.swpc.noaa.gov/}}. Around 3 years of solar flare data was obtained from the X-ray Solar Monitor (XSM) on board Chandrayaan-2 which works for the range of soft X-rays. This solar flare data was taken from the existing SD-CH2 (abbreviated as SuryaDrishti catalogue Chandrayaan-2) dataset, which contains 6266 solar flares for the September 2019 to November 2022 time interval \citep{valluvan_solar_2024}. Then we identified all type II and type IV radio bursts from the SWPC event list \footnote{\url{https://www.swpc.noaa.gov/products/solar-and-geophysical-event-reports}} for the same time interval as the SD-CH2 dataset. SWPC's event list gives parameters like onset, peak, and end times; location; peak frequency; intensities; their active regions; observatory, etc. For the SD-CH2 dataset time interval, we found about $\approx 4949$ radio bursts of all types. We chose the solar flare data from XSM/Chandrayaan-2 because of the good sensitivity of the silicon drift detector (SDD) in the soft X-ray energy range (1-15 keV), which gives a temporal resolution of 1 sec and energy resolution of 175 eV at 5.9 keV \citep{shanmugam2020solar, Mithun2020, Mithun2021}. In this work, this is the first time radio burst data has been analysed and reported alongside XSM/Chandrayaan-2. Finally, we obtained a set of 30 events listed in Appendix \ref{app:event_catalogue} as Table \ref{tab:2} and \ref{tab:3}.

\begin{figure}
    \centering
    \includegraphics[width=0.7\linewidth]{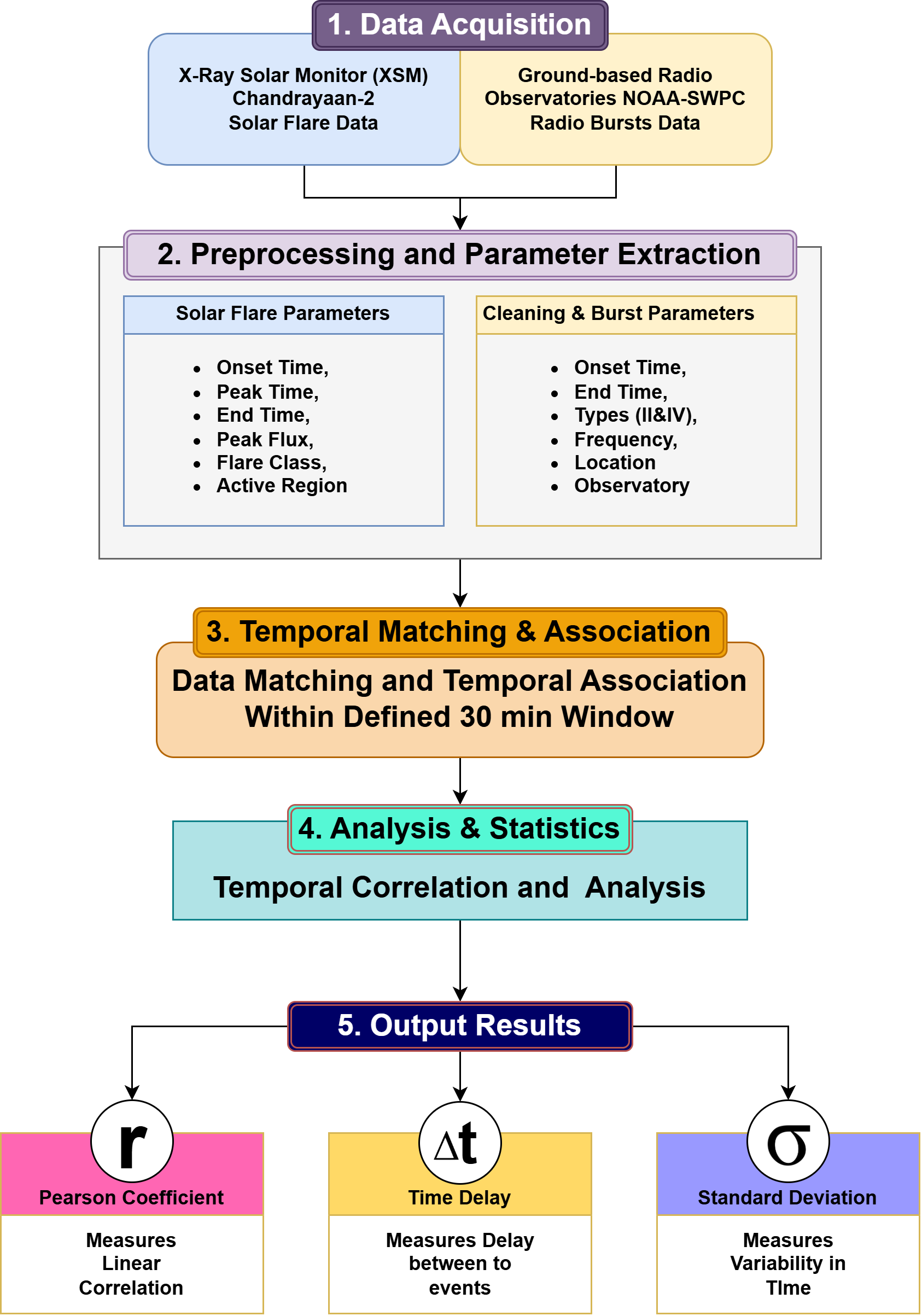}
    \caption{Flowchart of the analysis pipeline used to correlate the type II and type IVm, solar radio bursts with solar flares of different energy classes. The temporarily associated dataset after matching for a time-defined window of $\pm30$ min will yield statistical variables that ensure the relationship of type II and type IVm radio bursts with XSM CH-2 detected solar flares. }
    \label{fig:1}
\end{figure}

\subsection{Methodology} 
    \label{Methodology}

To study the statistical temporal relationship of type II and type IVm radio bursts with solar X-ray flares, we designed an analysis pipeline based on temporal correlation. At first, we compiled solar X-ray flares and type II and type IVm radio bursts data after checking that, XSM/Chandrayaan-2 having 1 sec temporal resolution and radio spectrographs having 3 sec cadence. Then we applied the temporal matching algorithm to identify and match the associated events between type II and type IVm radio bursts separately with solar X-ray flare data for a defined time window. For each class of solar flares, we extracted datasets with their associated type of radio bursts. After obtaining the clean datasets, we then correlated the XSM CH-2 solar flares and radio bursts datasets based on their precise temporal correlation, using a $\pm30$ min time window around the onset time of the solar flare. Figure \ref{fig:1} describes the flowchart of the data processing and analysis pipeline. See \citep{potdar2026association} for more detailed methodology and data analysis. In addition, we also identified the active regions (AR) and AR locations associated with flares and radio bursts; see Appendix \ref{app:event_catalogue}.

\begin{figure}[htbp]
\centering

\includegraphics[width=0.46\linewidth]{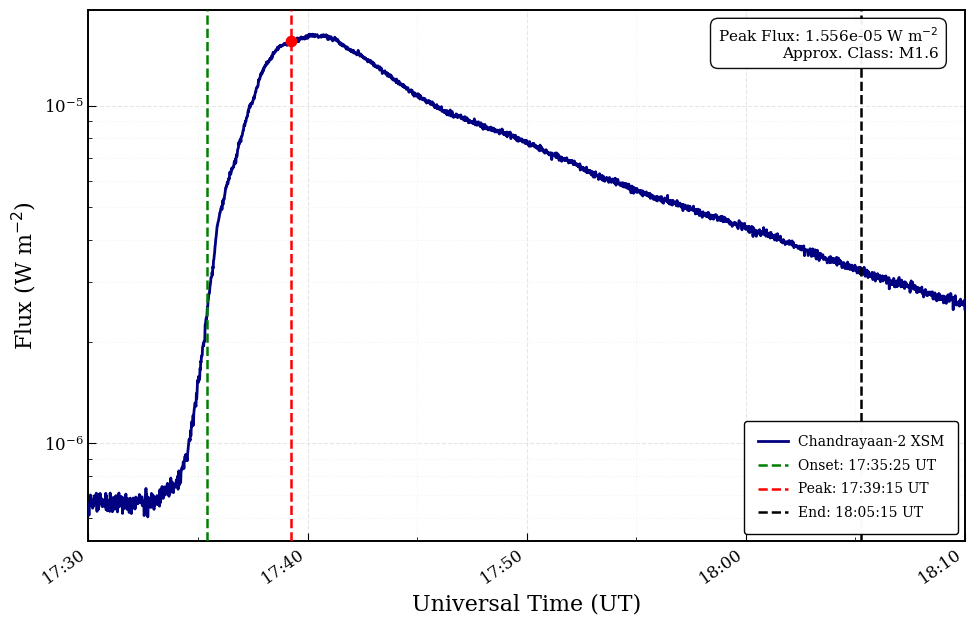}
\hfill
\includegraphics[width=0.53\linewidth]{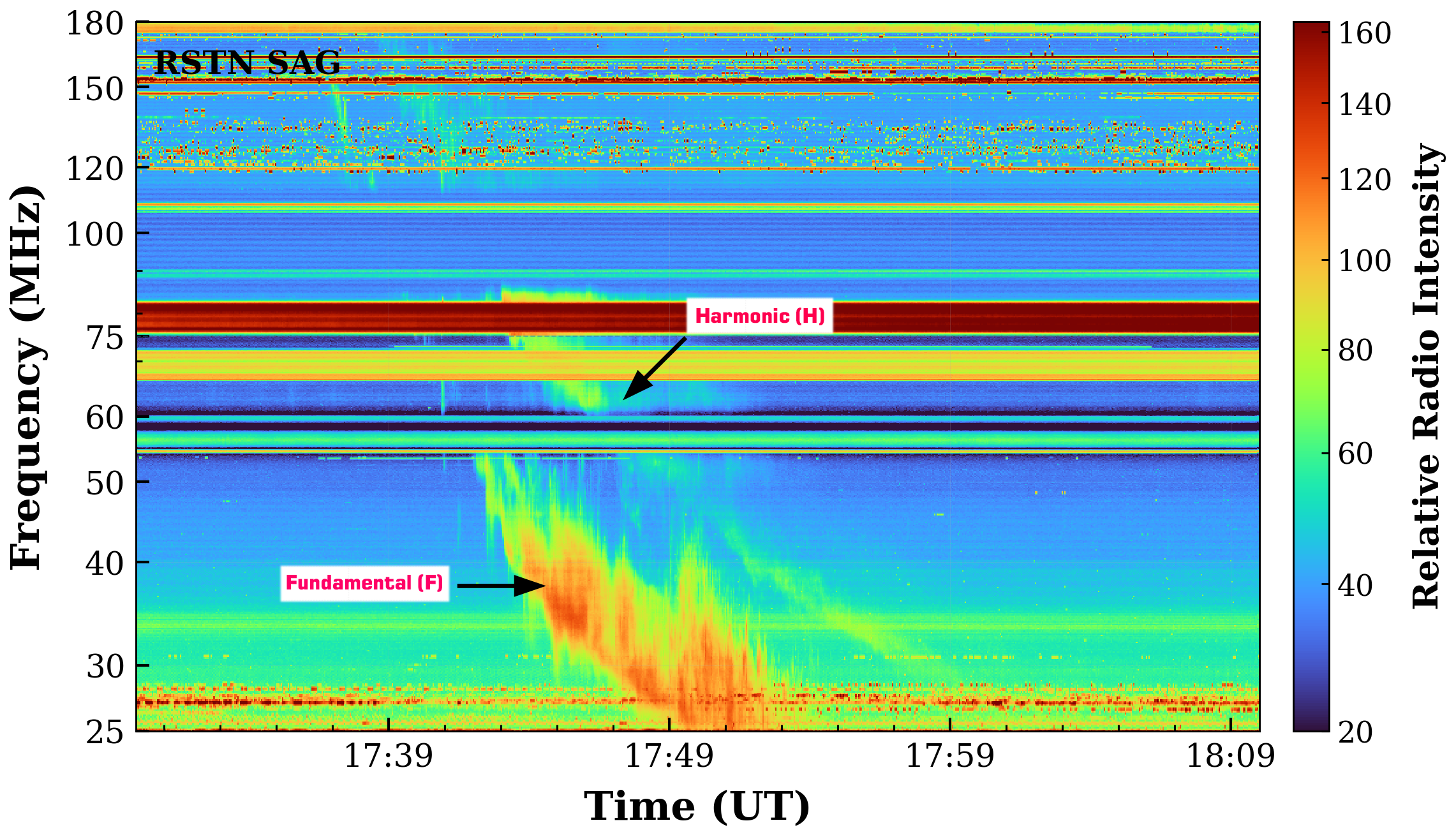}

\caption{Left Panel: X-ray light curve of the M1.6-class solar flare observed on 2 March 2022 by the X-ray Solar Monitor (XSM) on board Chandrayaan-2. Peak time of the flare: 17:39:15 UT. This flare data was obtained from the PRADAN Portal of ISRO: \url{https://pradan.issdc.gov.in/}.
Right Panel: Corresponding radio dynamic spectrum derived from data from the Sagmore Hill Observatory, showing a type II burst between 17:36:00 UT and 17:59:00 UT. Here we can observe fundamental frequency and its harmonic in this radiospectra that indicating type II burst. The type II burst occurs in the impulsive phase of the flare, as shown in this figure. The onset and end time of the flare are identified by the GOES standard criterion.}
\label{fig:2}
\end{figure}
\begin{figure}[htbp]
\centering

\includegraphics[width=0.46\linewidth]{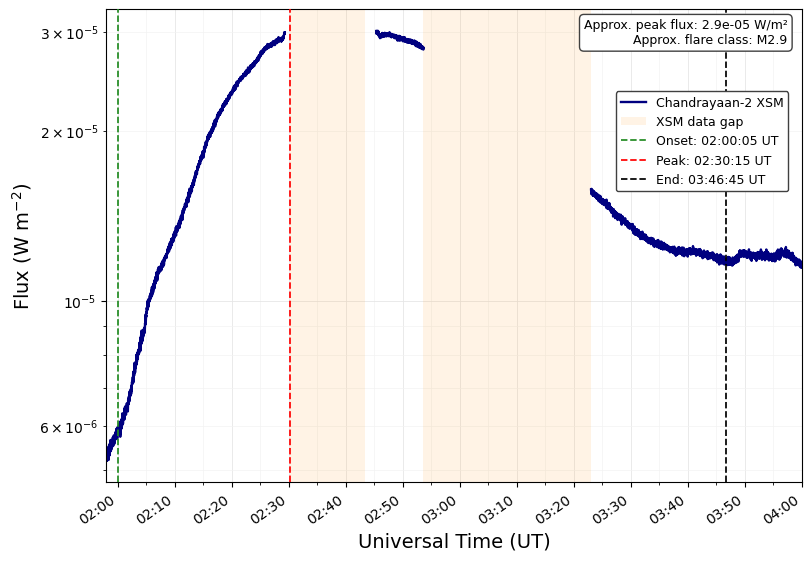}
\hfill
\includegraphics[width=0.53\linewidth]{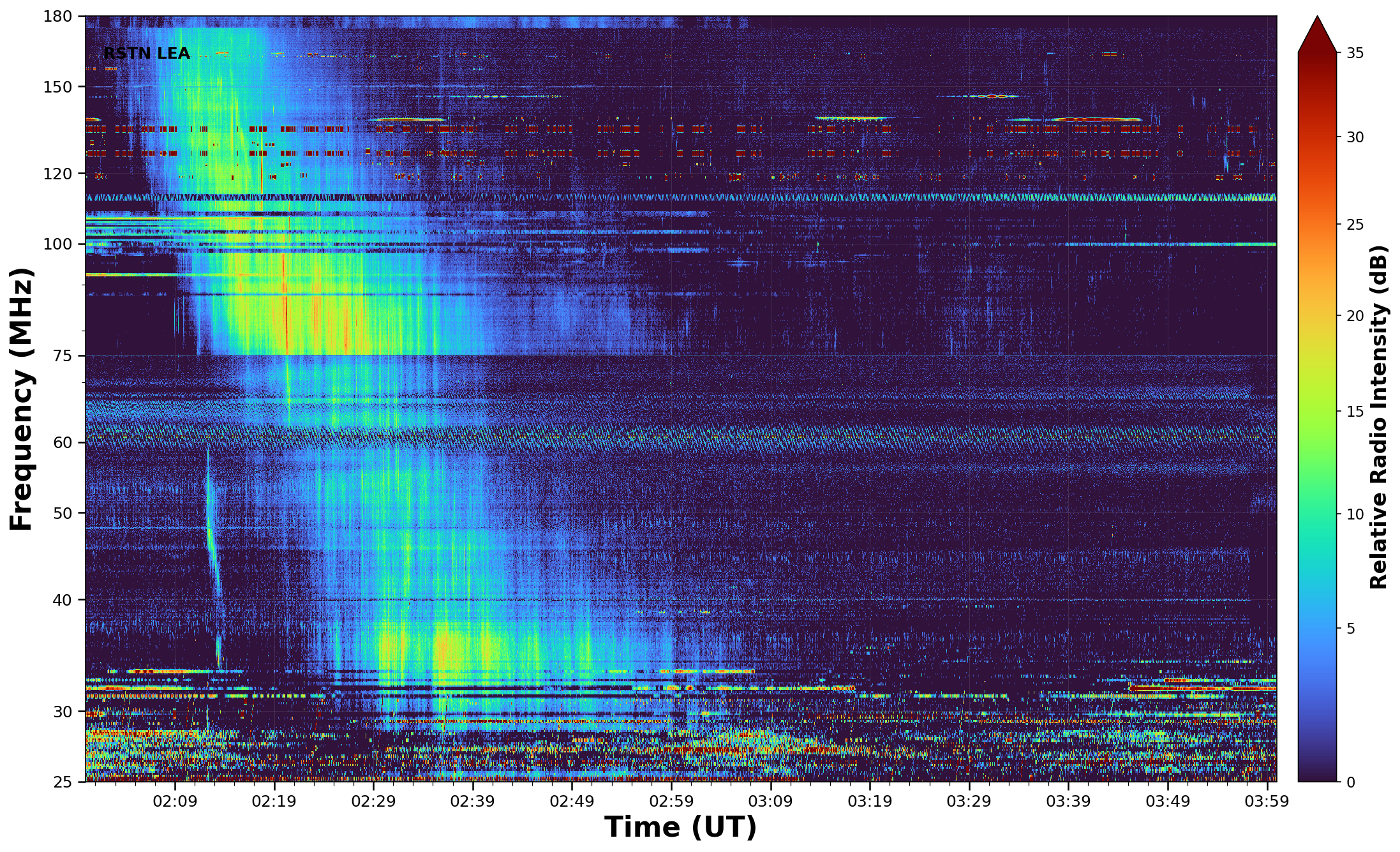}

\caption{Left Panel: X-ray light curve of the M2.9-class solar flare observed on 27 August 2022 by the X-ray Solar Monitor (XSM) on board Chandrayaan-2. The flare occurred between 02:00:05 UT and 03:46:45 UT, and the peak time of the flare was 02:30:15 UT. Pale orange bands in the light cure plot indicate data gap in XSM coverage.
Right Panel: Corresponding radio dynamic spectrum derived from data from Learmonth Observatory showing a type IV burst between 02:12:00 UT and 03:04:00 UT. Here, we can observe that the type IVm radio burst i.e. broadband continuum emission that appears to be drifting progressively to lower frequencies in the dynamic spectrum.}
\label{fig:3}
\end{figure}

\subsection{Data Analysis} 
  \label{Data Analysis}
On the basis of the correlation of temporal relations of flare and burst events, we performed statistical analysis. We calculated the Pearson Product-moment correlation (r), which is a measure of linear correlation between solar flare and radio burst timings. Pearson correlation coefficient is the ratio of the covariance of the variables to the product of their standard deviations. Its value ranges from $-1$ to $+1$, which is a normalized covariance measurement. We used bootstrap resampling for calculating uncertainty in the Pearson correlation coefficient \citep{Efron1993}.
We also measured other statistical variables such as the time delay ($\Delta{t}$ in min) and the standard deviations ($\sigma$). The time delay was calculated as the difference between the solar flare and the radio burst for onset and end times. For end time delays, we observed that negative time delay values imply only if the radio burst ended before the flare termination time. To measure the variability in the time differences, we used standard deviations; minimum $\sigma$ values indicate less variable and more consistent timing relation, whereas larger $\sigma$ values imply more dispersed and less consistent timing relation.

\section{Results} 
      \label{sec:3}      

We correlated the type II and type IVm radio bursts radio emission observed from ground-based radio spectrographs, with solar flares observed by the X-ray Solar Monitor (XSM) onboard Chandrayaan-2, as per the methodology described above. We found that, out of 30 moving bursts, 23 are type II and 7 are type IV events, including 11 complex events. On the basis of the derived statistical variables below, we present the results for both type II and type IVm bursts with their associated solar flares.

\subsection{Type II radio bursts} 
  \label{Type II Bursts}

\begin{figure}
        \centering
        \includegraphics[width=1\linewidth]{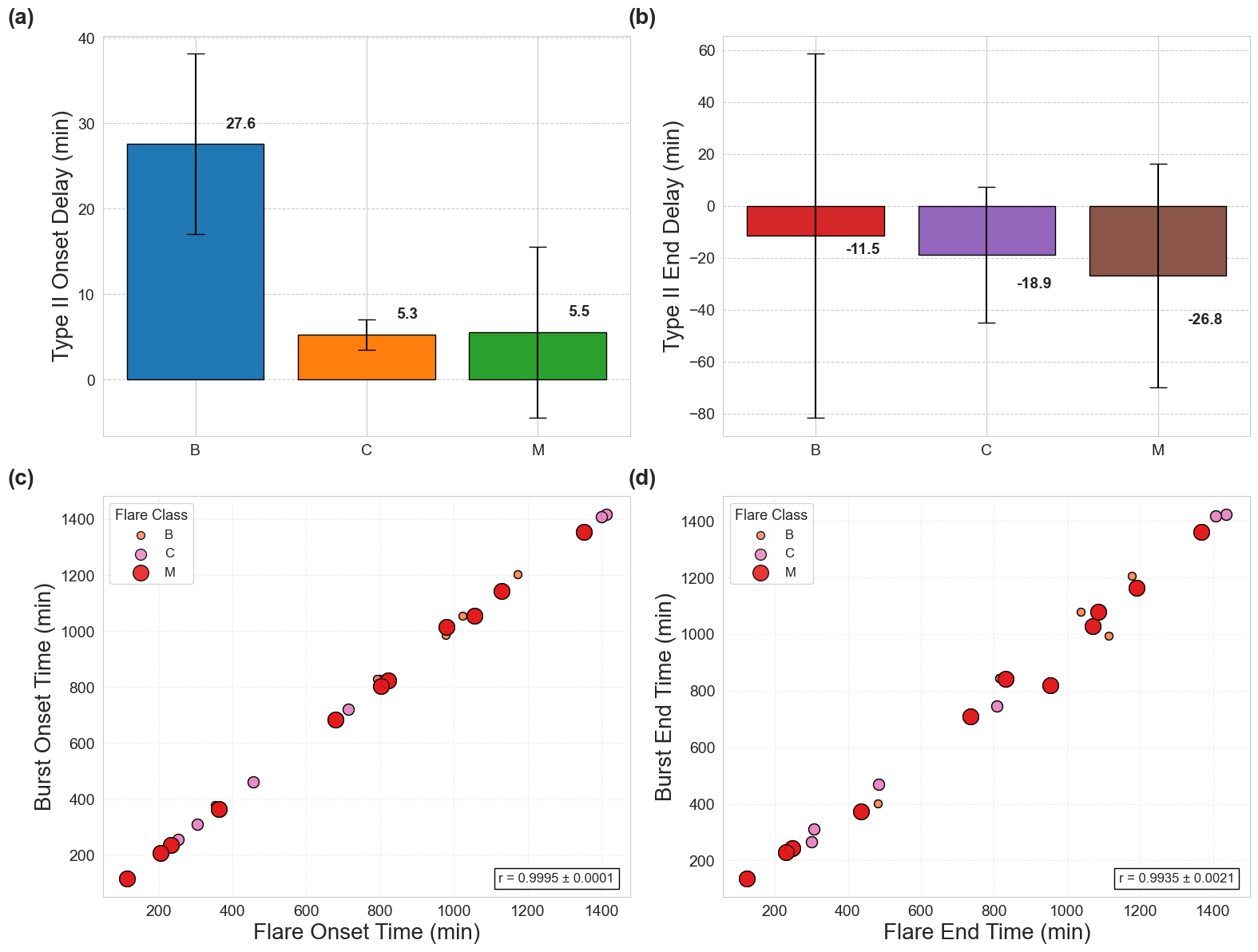}
        \caption{Top panel: Histogram plots of type II burst onset and end-time delays with respect to associated B-, C-, and M-class solar flares. (a)-Onset delay across flare energy classes shows varying mean onset time delay with flare energies. The minimum delay was observed with respect to stronger and more energetic flares, while a large delay was found to be associated with weaker energy flares. 
        This suggests rapid shock generation for energetic flares. (b)- End time delays increase in the negative delay scale, suggesting type II radio bursts ending before flare completion. Stronger flares end very early, and then the end delay increases as flare energy decreases. Bottom panel: Scatter plots showing Pearson correlation coefficient for type II onset and end times and associated solar flares.}
        \label{fig:4}
\end{figure}

Type II radio bursts were found to be associated with B-, C-, and M-classes of solar flares detected by XSM Chandrayaan-2. We found a strong Pearson correlation coefficient ($r\approx0.99\pm0.0001$) between the onset of solar flares and radio bursts; this suggests a positive correlation found for these events, as shown in the bottom right of figure \ref{fig:4}. Also, in the end-time analysis of type II radio bursts with associated solar flares, we found a correlation coefficient of ($r\approx0.99\pm0.0021$); refer to the bottom left of Figure \ref{fig:4}. The top panel of Figure \ref{fig:4} shows the mean time delay between type II radio bursts and associated B-, C-, and M-class solar flares. After calculating the time delays of type II radio bursts across flare energies (classes), we found positive onset delays and negative end time delays. The top-right plot of Figure \ref{fig:4} shows average onset time delays of type II radio bursts across different classes of flares. Mean onset delays for B-, C-, and M-classes of flares were $27.6$ min, $5.3$ min, and $5.5$ min with standard deviations of $\pm10.5$ min, $\pm1.7$ min, and $\pm10.0$ min respectively. For moderate B-class solar flare, we found a large value of mean delay of $\approx{28}$ min as compared to strong flare classes C and M, which exhibited mean time delay around $\approx{5}$ min mean delay. With this, we found that the onset time delay decreases with increasing flare energy, i.e., flare energy-dependent time delays found in type II burst onset analysis. For the end time analysis of type II radio bursts, we found negative time delays that only indicate the radio bursts are ending before the decay of the solar flare. We found negative end delays of $-11.5$ min, $-18.9$ min and $-26.8$ min with $\pm70.1$ min, $\pm26.2$ min and $\pm43.1$ min, respectively, with more scattered standard deviation values for solar flare energy classes B, C and M respectively; see top left figure \ref{fig:4}. Here we observed that the end time delay value increases with flare energy class in negative scale, which indicates that the type II bursts are ending faster than the solar flare end time.

\subsection{Type IVm bursts} 
  \label{Type IV Bursts}
  
\begin{figure}
    \centering
    \includegraphics[width=1\linewidth]{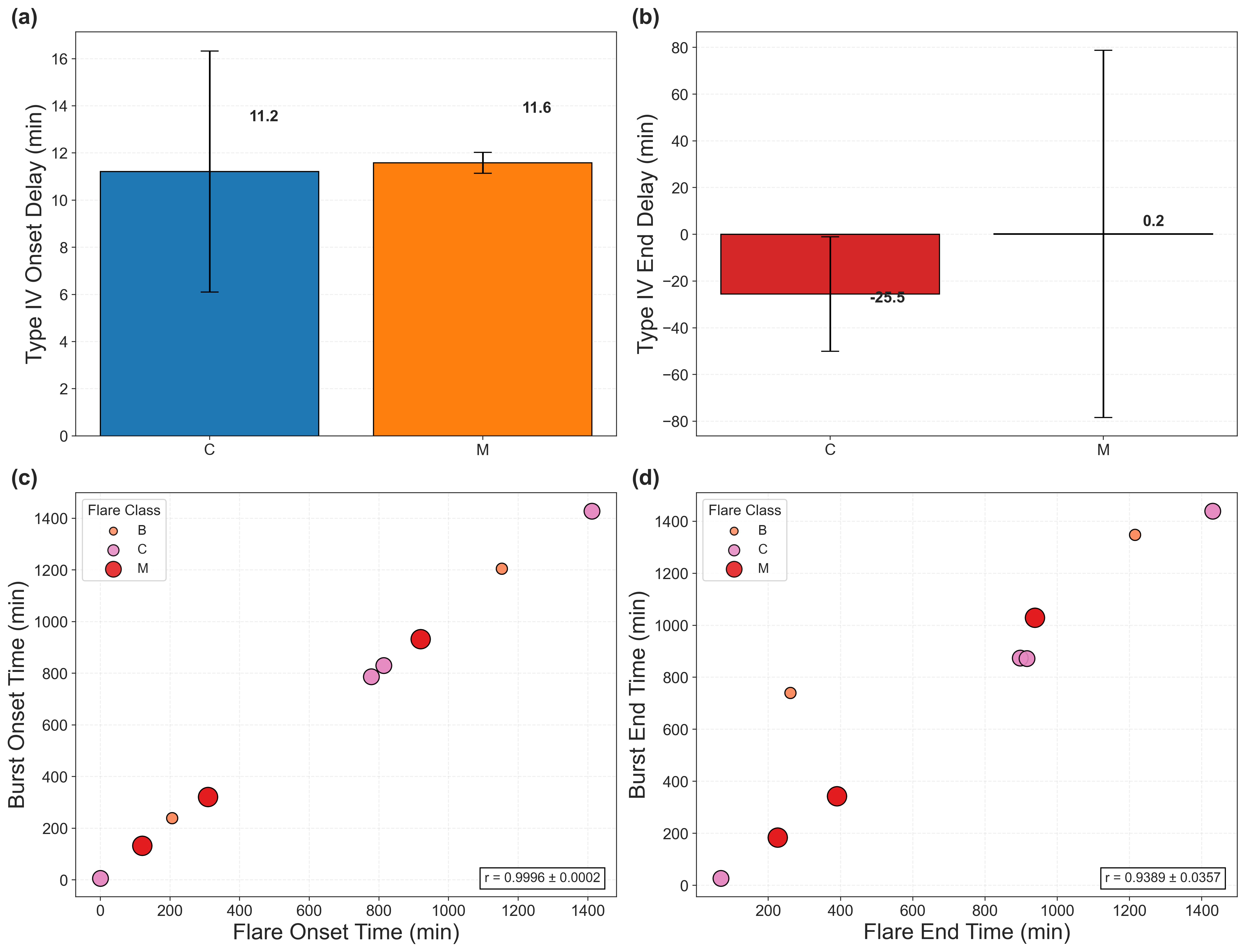}
    \caption{Top panel: Histogram plots of type IVm burst onset and end-time delays with respect to associated C-, and M-class solar flares. (a)- Onset delay across flare energy class observed to be consistent with a mean onset delay of 11.4 min across flare classes; however, large variability is seen in C-class flares as compared to M-class flares. (b)- End time delays of type IVm bursts with solar flare energy class as shown in the figure. The end time delays of type IVm bursts are observed to be scattered with very large values. Bottom panel: Scatter plots showing Pearson correlation coefficient for type II onset and end times and associated solar flares.}
    \label{fig:5}
\end{figure}

Type IVm radio bursts were found to be associated with C-, and M-classes of solar flares. For these type IVm bursts and associated solar flares, we found a positive correlation of ($r\approx{0.99}\pm0.0002$), as with type II radio bursts for the onset times, as shown in the bottom-right Figure \ref{fig:5}. We calculated the Pearson correlation coefficient of ($r\approx0.94\pm0.0357$) for end times of type IVm bursts and associated solar flares; refer to Figure \ref{fig:5} bottom left. We observed 11.4 min average onset time delay for type IVm radio bursts, while each class exhibited an onset mean delay of $11.2$ min and $11.6$ min for C-, and M-classes, with $\pm5.1$ min and $\pm0.4$ min spread, respectively, as shown in the top-left Figure \ref{fig:5}. In the case of end time delays of type IVm, we observed end time delays of $-25.5$ min and $0.2$ min with a highly scattered spread of $\pm24.5$ min and $\pm78.6$ min for C-, and M-Classes. The negative mean delay of C-class flares indicates that the type IVm radio emission terminates prior to the end of the associated flare, whereas the near-zero mean delay of M-class flares indicates that the termination times of the type IVm radio emission and the associated flares are approximately coincident. However, the large error bar of M-class flares suggests that there is a large variability in the end-time delays.

\begin{figure}[htbp]
\centering

\includegraphics[width=0.39\linewidth]{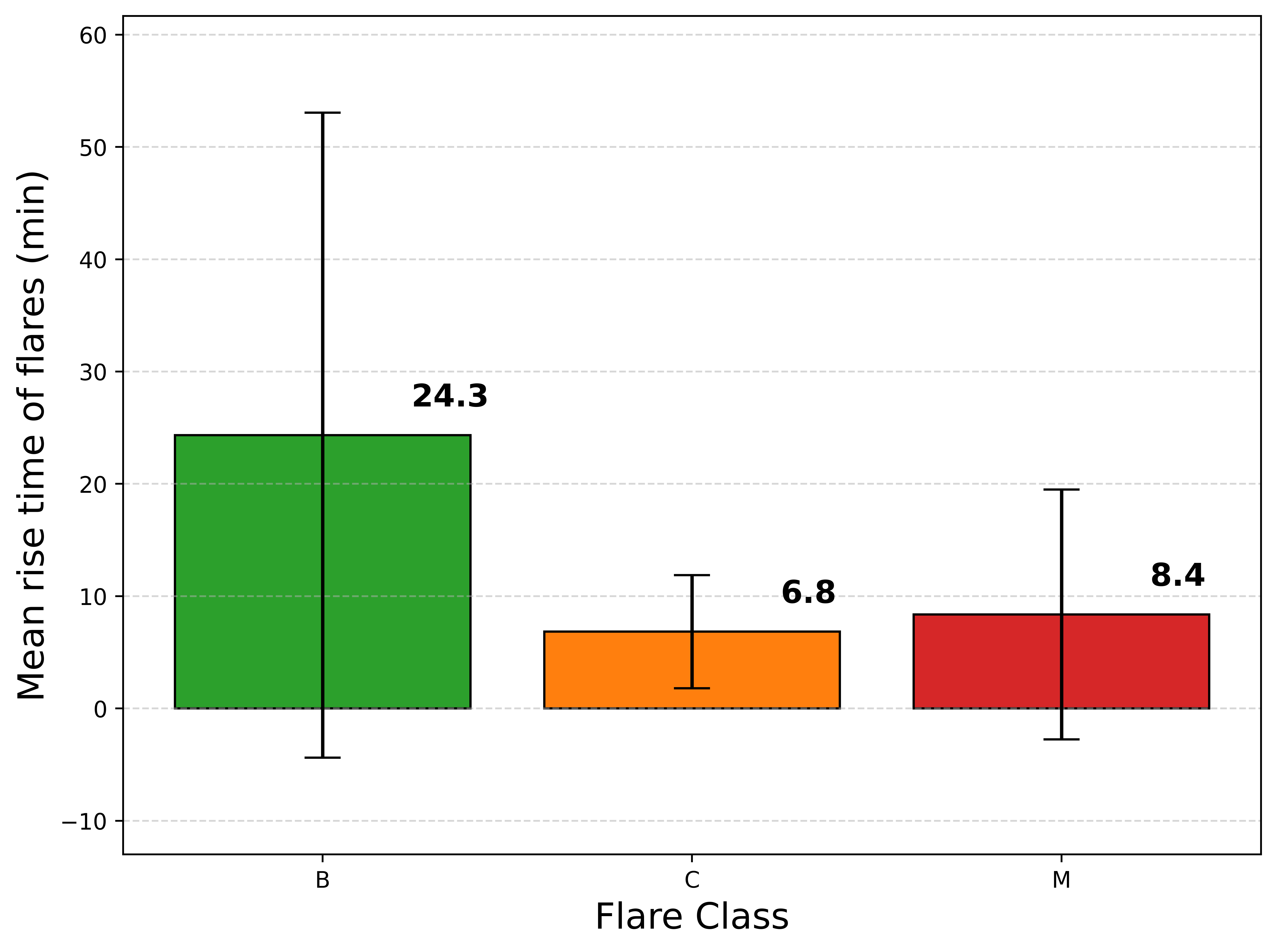}
\hfill
\includegraphics[width=0.59\linewidth]{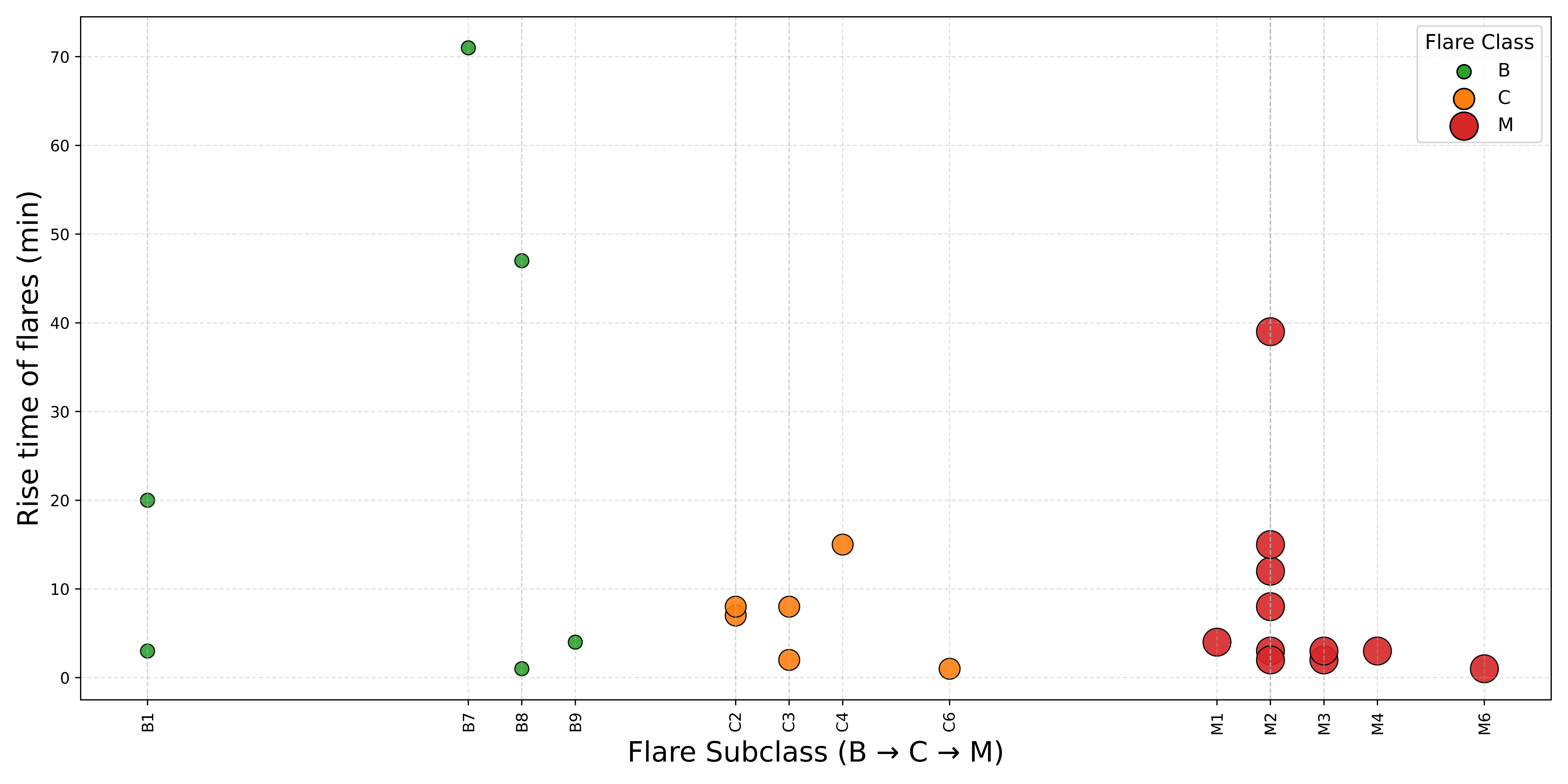}

\includegraphics[width=0.39\linewidth]{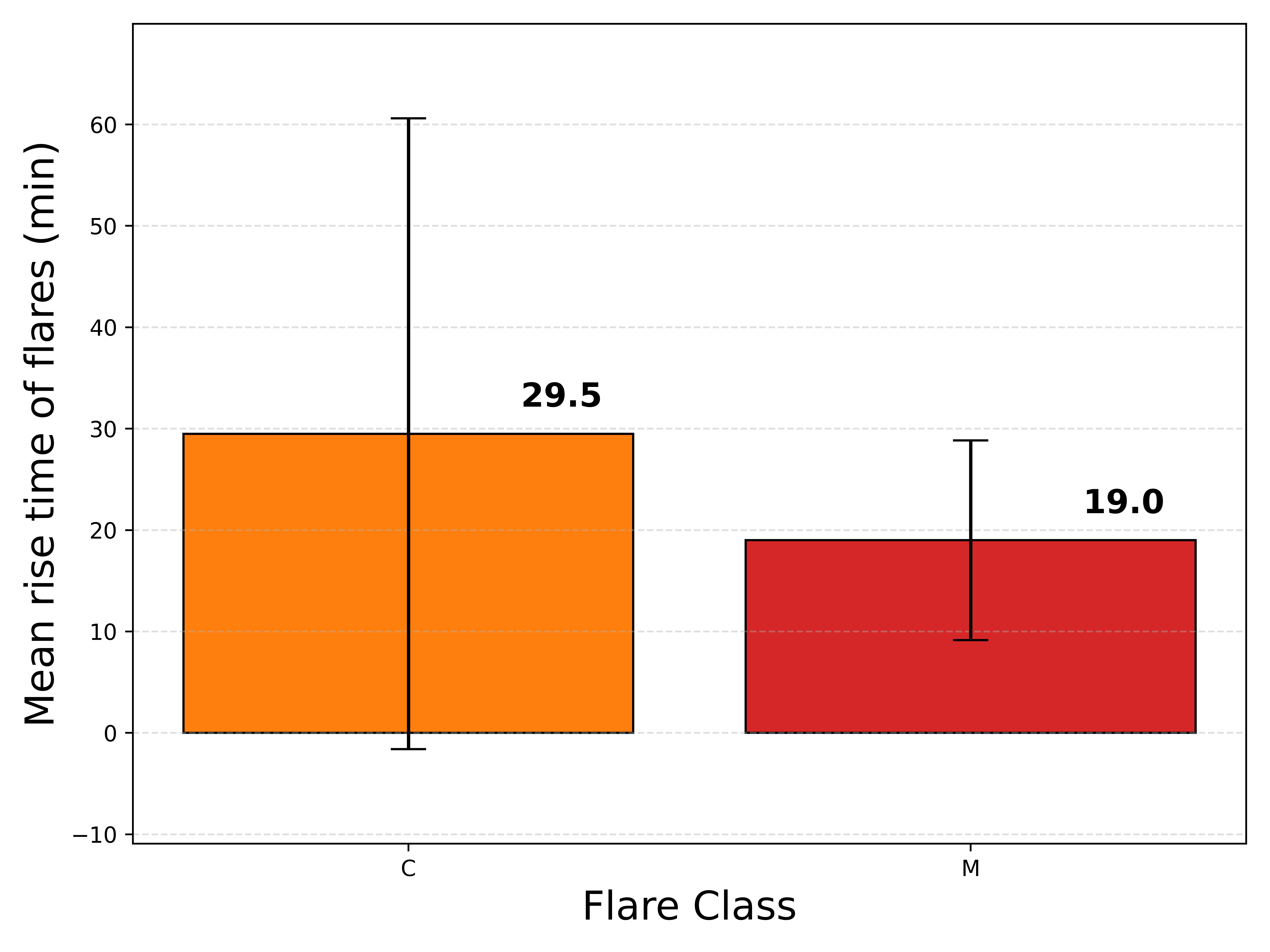}
\hfill
\includegraphics[width=0.59\linewidth]{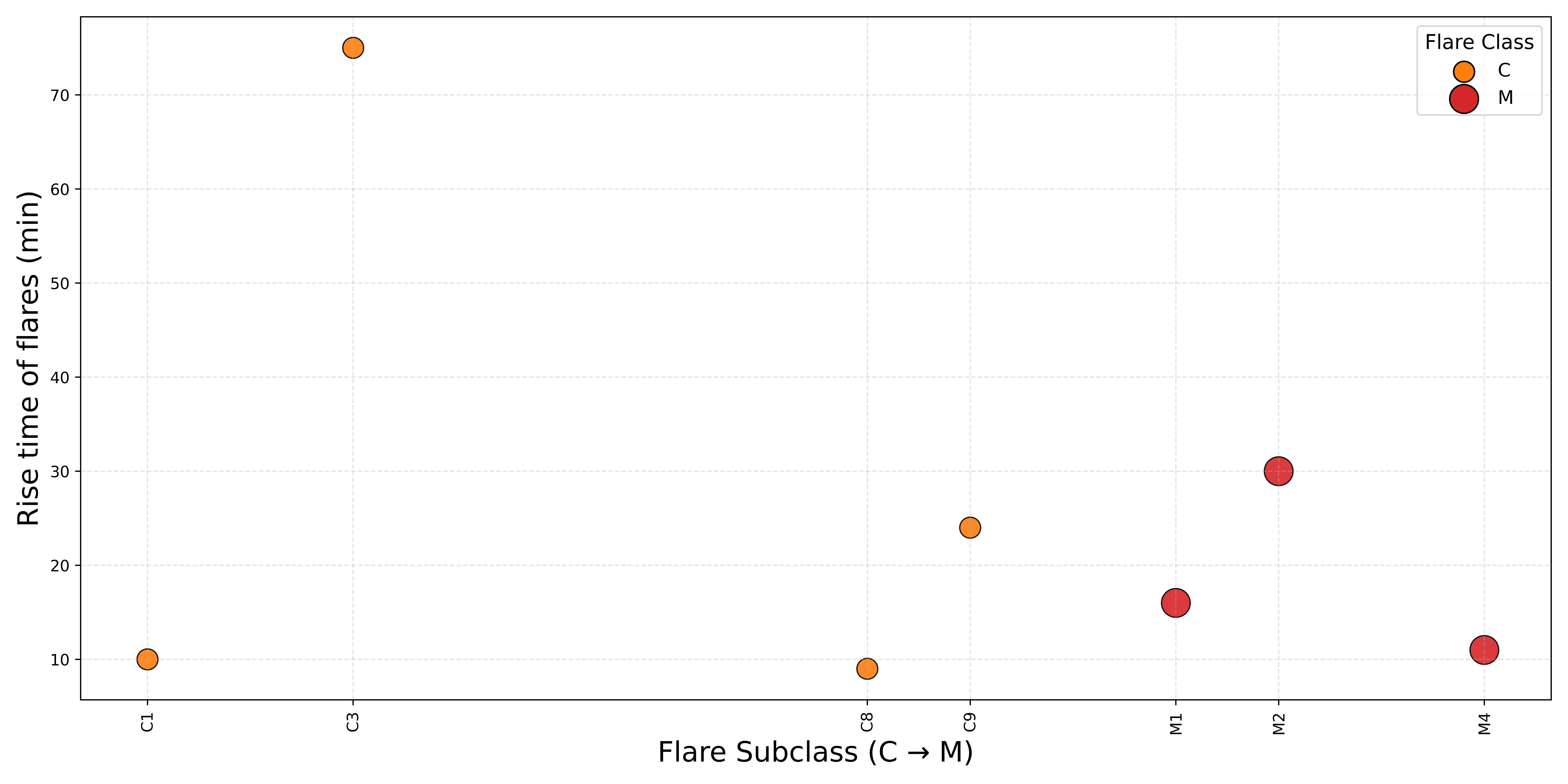}

\caption{Top Panel: Rise time of flares associated with type II radio bursts plotted against their energy classes. The top-left plot shows the mean rise time of flares, while the top-right scatter plot shows the rise time of individual flare energy sub-classes. Bottom panel: Rise time of flares associated with type IVm bursts. Likewise top left panel, bottom left plot show mean rise times of flare while bottom right scatter plot show rise time of flare sub-classes. The definition of flare rise time is the time period between flare onset and peak. These distributions indicate differences in flare rise times at different energy classes, with the majority of the associated flares peaking within 20 min for type II radio bursts and 30 min for type IVm radio emission.}
\label{fig:6}
\end{figure}

\subsection{Flare rise time Analysis} 
  \label{Rise time analysis}

In Figure \ref{fig:6}, the rise time of solar flares associated type II and type IVm radio bursts is plotted with their mean rise time and rise time of flare sub-classes as well. The rise time was observed to vary with respect to associated flare energy classes. For flares associated with type II bursts, we observed a large rise time of $\approx24.3$ min for moderate C-class, while strong M-class flares showed small rise times of 6.8 min and 8.4 min, respectively. The flare sub-class plot showed that the rise time scattered for more due to very few outlier events. Hence, in general, we can observe and confirm that stronger flares introduce very efficient electron acceleration that leads to the formation of rapid shocks. It is also observed for flares associated with type IVm bursts that C-class exhibited 22.8 min while M-class showed 13.9 min rise time, as described in the bottom panel of the Figure \ref{fig:6}. From the scatter plots of Figure \ref{fig:6}, it is observed that most of the type II radio burst events, i.e., 20 out of 23 ($\approx87\%$), occurred in the $+20$ min window of rise time of solar flares, while 6 out of 7 type IVm radio burst events, i.e., ($\approx86\%$), occurred within the $+30$ min window of rise time of flares.

\subsection{Speeds of type II and type IVm radio bursts} 
  \label{Speeds of radio bursts}

The propagation speeds of both type II and type IVm radio bursts were measured manually by identifying the starting and ending frequencies as well as the times of occurrence from the SWPC event list. The frequency data were then processed with the help of a coronal density model based on a density enhancement factor of four in relation to the Newkirk model (4× Newkirk). The mean speed of $\approx954$ $km/s$ was obtained for type II bursts and $\approx379$ $km/s$ for type IVm bursts. It is therefore observed that the speed of type II bursts is greater than that of type IVm bursts.

\subsection{Properties of CMEs associated with type II and type IVm radio bursts} 
  \label{CME Prorperties}

The type II and type IVm radio bursts frequently occur along with coronal mass ejections, providing information about electron acceleration, shock formation, and eruptive structure evolution in the solar corona and its propagation to the interplanetary medium \citep{morosan_moving_2021, kumari_type_2023}. The electrons accelerated at coronal shocks are responsible for type II radio emission occurrences while the energetic electron which are trapped within coronal magnetic structures (moving) leads to type IVm radio emission. Type IVm radio bursts were identified based on their spectral properties described by \cite{Kumari2021}, in which the frequency drift rate of the type IV bursts along with the duration are used to identify the stationary and moving type IV radio bursts. To investigate the association of CMEs with moving radio bursts, we examined 30 events considered in this study. Of these, 24 events ($\approx80\%$) were found to be CME-associated, including eruptions that are strong and weak, while 6 events were not associated with any CME event. Out of these 24 CME-associated bursts, 19 were type II radio bursts, and 5 were type IVm bursts.

We further investigated the properties of associated CMEs using their angular widths and linear speeds as well. We followed the classification by \cite{morosan_moving_2021}, in which CMEs were classified as slow ($v_{\mathrm{CME}}\leq{500}$ $km/s$) or fast ($v_{\mathrm{CME}}>500$ $km/s$) and narrow ($W_{\mathrm{CME}}\leq60^{\circ}$) or wide ($W_{\mathrm{CME}}>60^{\circ}$). Among the 24 associated CMEs, 18 ($\approx75\%$) were fast, 6 ($\approx25\%$) were slow, 19 ($\approx79.2\%$) were wide, and 5 ($\approx20.8\%$) were narrow. 19 CMEs associated with type II bursts were identified, of which 14 ($\approx73.7\%$) were fast, and 5 ($\approx26.3\%$) were slow. Also, 15 ($\approx78.9\%$) were wide and 4 ($\approx21.1\%$) were narrow. 4 of the 5 CMEs associated with type IVm were fast ($\approx80\%$), and 1 was slow ($\approx20\%$). The angular-width distribution showed 4 ($\approx
80\%$) to be wide and 1 ($\approx20\%$) narrow.

\section{Discussion} 
     \label{sec:4}

Using statistical analysis, we investigated the temporal behavior of these radio bursts and solar flares detected by XSM on board Chandrayaan-2 and found a strong association between these events. We observed temporal patterns that provide insights into physical processes like electron acceleration, Magnetic reconnection, and shock formation in the solar corona. In this section, we discuss the results and their interpretation.

We found a strong positive correlation coefficient between the onset times of type II and type IVm bursts and associated solar flares ($r\approx0.99$); the end-time relationship between type II bursts and associated flares exhibited a correlation coefficient of ($r\approx{0.99}$), while for end times of type IVm radio bursts, we obtained correlation coefficient of ($r\approx{0.95}$). These Pearson correlation coefficient values indicated that these bursts we correlated are strongly associated with solar flares detected by XSM Chandrayaan-2. The mean onset time delays for type II radio bursts were found to vary with solar flare energies. For less energetic solar flares of the B-class, we found a $27.6$ min onset delay, while for moderate C-class and strong M-class, an approximately $(5-6)$ min onset delay was observed; see Table \ref{tab:1}. From this, we found that the onset time delay for type II radio emission depends on the energy of solar flares, and it was interpreted that stronger flares such as C and M introduce rapid coronal shock formation during the solar energetic eruptive events. If some shock is associated with weaker B-class solar flares, then it takes some time for generation of shock, as we have observed some more delay in type II bursts associated with B-class flare. In the case of end time analysis of type II radio bursts with associated flares, we observed negative end time delay values that indicated the type II burst ending before the end of the solar flare. The end time delay is increasing with flare energy class in the negative delay scale, M-class showed a $-26.8$ min delay, C-class showed $-18.9$ min, while B-class showed a $-11.5$ min delay observed. This implies that the type II radio burst associated with the more energetic flare, like the class M flare, exhibits very early termination with respect to flare decay, and this early ending of the type II burst tends to a greater delay as the flare energy class decreases. This may be due to a weakening of the coronal shock as it propagates forward to lower coronal density, i.e., due to the changing plasma environments along the propagation route. From the onset and end time analysis discussed above, it is confirmed that type II bursts associated with stronger or more energetic solar flares lead to rapid coronal shock formation.

Type IVm radio bursts showed somewhat consistent onset-time delays for C-, and M-class solar flares with mean delays of 11.2 min and 11.6 min, respectively, resulting in an overall mean of about 11.4 min. Although there is a larger standard deviation for C-class flares, the similar mean delays imply that there is no strong dependence of type IVm onset time on flare class. The delayed onsets may reflect the time required to develop eruptive magnetic structures and to accumulate or confine energetic electrons responsible for the type IVm emission. In contrast, the end times showed large scatter, with mean end delay values of $-25.5$ min for C-class flares and 0.2 min for M-class flares, suggesting that type IVm emission usually stopped before the associated C-class flares terminated, while its cessation was on average nearly coincident with M-class flares. But the much larger standard deviation for M-class flares indicates significant variability from one event to another, meaning termination of type IVm emission is not systematically controlled by flare intensity.

It is almost always the case that the onset delays observed for type II radio bursts are quite frequent for solar flare events, which leads to variation of Alfvén speeds with height in coronal regions. In the lower corona, magnetic fields are strong and then decrease with height as the magnetic field falls more quickly with height than density does, so a shock will not form unless and until the disturbance goes beyond the local magnetosonic fast-mode speed, which is the Alfvén speed. So, with increasing height, the Alfvén speed decreases, and the Mach number associated with the moving disturbance increases with constant speed, which leads to the generation of stronger shocks \citep{white_solar_2024}. So, from the earlier assumptions discussed above, it is confirmed that our results are consistent with earlier theories and observations, and this also validates the very short onset delays of type II bursts with respect to stronger flares' onset, and introduces rapid coronal shocks. 

In the rise time temporal analysis of solar flares, we observed that most of the type II radio bursts occurred within a $+20$ min window of the rise time of associated solar flares, while type IVm radio bursts occurred within a $+30$ min window, as shown in Figure \ref{fig:6}. This also suggested that the $20-30$ min window can be used to detect and predict energetic eruptive events like coronal mass ejections from flare onset \citep{kumari_type_2023}. The rise time is found to be larger for small flares while shorter for moderate C-class and strong M-class solar flares. Most energetic M-class solar flares have very short rise times. This implies the flares evolve very fast in such cases, with shorter peak emission time. This behaviour is because of efficient electron acceleration and rapid magnetic energy release processes. The non-uniform rise time across the flare subclasses suggests that the temporal evolution of the solar flare is not only determined by flare intensity (energy) but also influenced by local magnetic environments, plasma conditions, and radio bursts generation.

The mean propagation speed of the type II bursts ($\approx954$ $km/s$) was significantly larger than that of the type IVm bursts ($\approx379$ $km/s$). This estimate was obtained based on the correlation between the measured frequency and time data and using the 4× Newkirk coronal density model; hence, the average speeds depend on the particular density distribution in the corona and on the definition of the burst boundaries. The faster average speed of the type II bursts could be related to their nature as propagating shock waves, while the type IVm emission may arise from accelerated electrons confined in the moving structures of the corona. However, the speed difference itself is not sufficient for defining any statistically significant distinction between these two types of bursts.

The CME association analysis shows that the majority of the type II and type IVm radio bursts in our sample are associated with fast and wide CMEs. \cite{morosan_moving_2021} found that ($\approx90\%$) of CME-associated moving radio bursts were associated with wide CMEs, while the present study found the value to be ($\approx79.2\%$). Furthermore, \citep{morosan_moving_2021} found that the type II bursts were mainly associated with slower CMEs, and the type IVm bursts were mainly associated with faster CMEs. Instead, we find that fast CMEs are the most frequent associations for both type II ($\approx73.7\%$) and type IVm ($\approx80\%$) bursts. These variations could be due to different event selections, observing coverage, and sample size. However, the dominance of fast and wide CMEs in our sample is broadly consistent with the CME–radio burst associations studied by \citep{morosan_moving_2021, Kumari2021, kumari_type_2023}, emphasizing the role of CME kinematics and expansion in the occurrence of these radio emission.

The association of type II bursts with fast and wide CMEs may be related to the formation and propagation of CME-driven shocks. However, the occurrence of both types of bursts with slower, narrower CMEs suggests that CME speed and angular width are not the only factors responsible for their generation. In the case of type II bursts, the formation of the shock is also determined by the local fast-mode magnetosonic speed and the conditions existing in the surrounding corona, and the type IVm radio emission is affected by the magnetic field configuration, the populations of energetic electrons, and the way in which these electrons are confined within the erupting structures. These results show that, even though the kinematics of CMEs are important when it comes to understanding type II and type IVm radio bursts, the coronal plasma and the magnetic environment surrounding them also play significant roles in determining whether such bursts occur and how they evolve.

\begin{table*}[ht]
    \label{tab:1}
\centerline
\caption{Mean time delays of type II and type IVm radio bursts with their associated flares}

\begin{tabular}{cccccc}

\hline

Phase &
Flare Class &
\multicolumn{2}{c}{Type II Bursts} &
\multicolumn{2}{c}{Type IVm Bursts} \\

\cline{3-6}

&
&
$\Delta t$ (min) &
$\pm\sigma$ (min) &
$\Delta t$ (min) &
$\pm\sigma$ (min) \\

\hline

Onset Time  & B & 27.6  & 10.5  & ---  & --- \\
            & C & 5.3   & 1.7   & 11.2  & 5.1  \\
            & M & 5.5   & 10.0  & 11.6  & 0.4  \\

\hline

End Time   & B & -11.5   & 70.1   & --- & --- \\
           & C & -18.9   & 26.2   & -25.5  & 24.5  \\
           & M & -26.8   & 43.1   & 0.2  & 78.6  \\

\hline
\multicolumn{6}{l}{\textit{$^{*}\Delta t$ (min): Mean time delay; $\pm\sigma$ (min): Standard deviation.}}
\end{tabular}
\end{table*}

\section{Conclusion} 
    \label{sec:5} 

In this work, we described the statistical analysis of the temporal correlation of type II and type IVm radio bursts from ground-based radiospectrographs and solar flares from the X-ray Solar Monitor (XSM) on board Chandrayaan-2. In this investigation, we found important temporal patterns that give insights into electron acceleration, magnetic reconnection, flare energetics, and fast shock generation. We analyzed 30 such bursts (23 type II and 7 type IVm). The first time successful identification and comparison of these events show that XSM soft X-ray observations can be used as an alternative to GOES data for flare-radio burst studies. The key investigations of our study are as follows:
\begin{itemize}
     
    \item Strong positive correlation coefficients were found for both the onset and end-time relationship of type II and type IVm radio bursts and solar flares. For type II onset time ($r\approx0.99\pm0.0001$) and for end time ($r\approx0.99\pm0.0021$), while in the case of type IVm, for onset we found ($r\approx0.99\pm0.0002$) and ($r\approx0.94\pm0.0357$) for end time. This value of the Pearson product moment coefficient confirmed that type II and type IVm radio bursts are associated with solar flares.

    \item Onset time delays of type II radio bursts were found to be variable with flare energies. We observed that bursts associated with small-scale B-class solar flares show larger onset delays of around $27.6$ min. Bursts associated with moderate C-class and Strong M-class flares have around $5-6$ min delays. This behavior implies that type II radio bursts associated with strong energetic flares introduce rapid coronal shock formation, as their onset delays were found to be much shorter.

    \item Increasing negative delays were found in the case of the end-time relationship of type II radio bursts and associated solar flares. This negative delay only indicates that the burst is ending before the end of the flare. An increase in negative delays with increasing flare energies suggests that bigger M-class flares end very early as compared to low-energy solar flares. This also interprets the rapid coronal shock formation process.

    \item Type IVm radio bursts showed relatively consistent mean onset delay of about 11.4 min for C- and M-class solar flares, indicating a lack of dependence on the strength of the flare. However, the large standard deviations obtained for end time delays, in particular for M-class flares, indicate a significant variability in the termination of the type IVm emission. The results indicate that the onset time of the type IVm emission is fairly stable in time, whereas the end time might be related to the evolution and confinement of energetic electrons in eruptive magnetic structures, not solely to the flare intensity.

    \item Additionally, we analyzed rise times of solar flares associated with type II and type IVm radio bursts and found that the temporal evolution of the solar flare is not only determined by flare intensity (energy) but also influenced by local magnetic environments, plasma conditions, and the radio bursts generations. Most of the solar flares associated with these solar bursts were observed to be occurring in the window of $+20$ min for $\approx87\%$ of type II occurrences, while a $+30$ min window for $\approx86\%$ of type IVm occurrences, so it suggested that a time window of $20-30$ min can be used to probe and predict solar eruptive events like coronal mass ejections.

    \item Mean propagation speeds of type II and type IVm radio bursts were estimated to be $954$ $km/s$ and $379$ $km/s$ using the 4× Newkirk coronal density model. It is evident from the above results that type II radio bursts have high propagation speeds because they are associated with propagating shocks in the corona, while type IVm bursts are caused by energetic electrons in moving magnetic structures.

    \item CME association studies indicate that the majority of the associated CMEs are wide ($79.2\%$) and fast ($75\%$). Most type II bursts are associated with fast CMEs ($73.7\%$), while $80\%$ of type IVm bursts are associated with fast CMEs. The majority of associated CMEs are thus fast and wide.

    \item For the first time, we used observations from XSM on board Chandrayaan-2 rather than the GOES flare data to characterize the soft X-ray flares associated with type II and moving type IV radio bursts. We chose XSM because of its proven sensitivity to microflares with peak fluxes below the GOES A-class level. None of the 30 radio burst events analyzed were associated with a sub-A class flare.
\end{itemize}

\renewcommand{\arraystretch}{1.2}
\setlength{\tabcolsep}{3pt}
\setlength{\LTpre}{6pt}
\setlength{\LTpost}{12pt}
\setlength{\arrayrulewidth}{0.4pt}

\newcolumntype{P}[1]{>{\raggedright\arraybackslash}p{#1}}

\newcommand{\nodata}{--}

\newcommand{\flaretimes}[3]{%
  \makecell[l]{Onset: #1\\Peak: #2\\End: #3}%
}

\newcommand{\bursttimes}[2]{%
  \makecell[l]{Onset: #1\\End: #2}%
}

\newcommand{\ARlink}[2]{\href{#1}{#2}}


\appendix

\section{Catalogue of solar flares associated with type II
and type IVm radio bursts}
\label{app:event_catalogue}

The catalogs of solar flares associated with type II and type IVm radio bursts are listed in this appendix. Flare start, peak, and end times and radio-burst start and end times are in Universal Time (UT). Frequency limits are in MHz. LEA, PAL, SAG, and SVI are the Learmonth, Palehua, Sagamore Hill, and San Vito stations, respectively. A double dash indicates the absence of information in the given catalog.


\begingroup
\footnotesize

\begin{longtable}{|
P{1.25cm}|
P{2.2cm}|
P{0.80cm}|
P{2.0cm}|
P{0.65cm}|
P{1.15cm}|
P{1.3cm}|
P{1.0cm}|}

\caption{Catalogue of solar flares associated with Type II radio bursts.}
\label{tab:2}\\
\hline
\textbf{Date} &
\textbf{Flare times (UT)} &
\textbf{Class} &
\textbf{Burst times (UT)} &
\textbf{Obs} &
\textbf{Freq. (MHz)} &
\textbf{AR Location} &
\textbf{Flare AR}\\
\hline
\endfirsthead

\multicolumn{8}{c}{\tablename\ \thetable{} -- continued}\\
\hline
\textbf{Date} &
\textbf{Flare times (UT)} &
\textbf{Class} &
\textbf{Burst times (UT)} &
\textbf{Obs} &
\textbf{Freq. (MHz)} &
\textbf{AR Location} &
\textbf{Flare AR}\\
\hline
\endhead

\hline
\multicolumn{8}{r}{Continued on next page}\\
\endfoot

\hline
\endlastfoot

23-09-2022 &
\flaretimes{13:17:15}{13:20:45}{13:34:45} &
B1 &
\bursttimes{13:50:00}{14:06:00} &
SAG & 25--170 & N10W18 & 13109\\
\hline

23-09-2022 &
\flaretimes{13:12:55}{13:32:15}{13:34:45} &
B1 &
\bursttimes{13:50:00}{14:06:00} &
SAG & 25--170 & N10W19 & 13109\\
\hline

28-03-2022 &
\flaretimes{19:33:55}{19:34:45}{19:37:15} &
B8 &
\bursttimes{20:04:00}{20:06:00} &
PAL & 25--180 & N12W09 & 12975\\
\hline

02-03-2022 &
\flaretimes{17:04:45}{17:08:25}{17:18:15} &
B9 &
\bursttimes{17:36:00}{17:59:00} &
SAG & 25--180 & N18E25 & 12958\\
\hline

28-09-2021 &
\flaretimes{05:52:55}{06:39:45}{08:02:15} &
B8 &
\bursttimes{06:20:00}{06:41:00} &
LEA & 25--85 & S27W51 & 12871\\
\hline

17-04-2021 &
\flaretimes{16:18:55}{17:29:05}{18:34:55} &
B7 &
\bursttimes{16:26:00}{16:35:00} &
SAG & 25--49 & \nodata & \nodata\\
\hline

29-09-2022 &
\flaretimes{11:54:35}{12:01:15}{13:28:45} &
C2 &
\bursttimes{12:00:00}{12:26:00} &
SAG & 25--180 & N12W09 & 13110\\
\hline

20-03-2022 &
\flaretimes{07:37:55}{07:45:05}{08:04:55} &
C3 &
\bursttimes{07:43:00}{07:49:00} &
LEA & 40--151 & N16E04 & 12971\\
\hline

13-03-2022 &
\flaretimes{23:32:35}{23:40:55}{23:56:55} &
C2 &
\bursttimes{23:37:00}{23:43:00} &
PAL & 35--134 & S27W91 & 12964\\
\hline

17-09-2021 &
\flaretimes{04:13:45}{04:28:25}{05:00:05} &
C4 &
\bursttimes{04:17:00}{04:27:00} &
LEA & 25--180 & S31W46 & 12870\\
\hline

28-08-2021 &
\flaretimes{05:04:05}{05:05:05}{05:07:45} &
C6 &
\bursttimes{05:09:00}{05:11:00} &
SVI & 30--82 & S28W10 & 12860\\
\hline

26-08-2021 &
\flaretimes{23:20:25}{23:22:45}{23:27:55} &
C3 &
\bursttimes{23:29:00}{23:37:00} &
PAL & 29--65 & S27E14 & 12860\\
\hline

29-08-2022 &
\flaretimes{16:20:35}{16:32:15}{17:50:45} &
M2 &
\bursttimes{16:55:00}{17:09:00} &
SAG & 25--180 & S27W91 & 13088\\
\hline

30-04-2022 &
\flaretimes{13:42:45}{13:45:05}{13:52:25} &
M4 &
\bursttimes{13:45:00}{14:03:00} &
SVI & 25--180 & N15W91 & 12994\\
\hline

21-04-2022 &
\flaretimes{01:54:05}{01:56:45}{02:04:25} &
M3 &
\bursttimes{01:57:00}{02:17:00} &
LEA & 25--180 & S23W29 & 12991\\
\hline

20-04-2022 &
\flaretimes{03:54:15}{03:55:45}{04:08:55} &
M6 &
\bursttimes{03:55:00}{04:03:00} &
LEA & 25--180 & N20E37 & 12992\\
\hline

17-04-2022 &
\flaretimes{22:31:45}{22:34:15}{22:48:15} &
M3 &
\bursttimes{22:34:00}{22:41:00} &
PAL & 25--180 & S31W75 & 12992\\
\hline

17-04-2022 &
\flaretimes{03:25:05}{03:27:45}{03:51:35} &
M2 &
\bursttimes{03:28:00}{03:50:00} &
PAL & 25--180 & N16W07 & 12990\\
\hline

02-04-2022 &
\flaretimes{13:22:15}{14:01:35}{15:55:55} &
M2 &
\bursttimes{13:23:00}{13:38:00} &
SVI & 25--180 & N13W80 & 12975\\
\hline

28-03-2022 &
\flaretimes{11:20:35}{11:28:45}{12:16:35} &
M2 &
\bursttimes{11:23:00}{11:50:00} &
SVI & 25--180 & N12W09 & 12975\\
\hline

02-03-2022 &
\flaretimes{17:35:25}{17:39:15}{18:05:15} &
M1 &
\bursttimes{17:36:00}{17:59:00} &
SAG & 25--180 & N18E25 & 12958\\
\hline

28-08-2021 &
\flaretimes{06:03:25}{06:06:05}{07:15:05} &
M2 &
\bursttimes{06:04:00}{06:13:00} &
SVI & 41--84 & S28W10 & 12860\\
\hline

07-05-2021 &
\flaretimes{18:50:45}{19:05:05}{19:51:45} &
M2 &
\bursttimes{19:02:00}{19:23:00} &
PAL & 25--180 & N24W74 & 12826\\
\hline

\end{longtable}
\endgroup


\begingroup
\footnotesize

\begin{longtable}{|
P{1.25cm}|
P{2.2cm}|
P{0.80cm}|
P{2.0cm}|
P{0.65cm}|
P{1.15cm}|
P{1.3cm}|
P{1.0cm}|}

\caption{Catalogue of solar flares associated with type IVm radio bursts.}
\label{tab:3}\\
\hline
\textbf{Date} &
\textbf{Flare times (UT)} &
\textbf{Class} &
\textbf{Burst times (UT)} &
\textbf{Obs} &
\textbf{Freq. (MHz)} &
\textbf{Burst AR} &
\textbf{Flare AR}\\
\hline
\endfirsthead

\multicolumn{8}{c}{\tablename\ \thetable{} -- continued}\\
\hline
\textbf{Date} &
\textbf{Flare times (UT)} &
\textbf{Class} &
\textbf{Burst times (UT)} &
\textbf{Obs} &
\textbf{Freq. (MHz)} &
\textbf{Burst AR} &
\textbf{Flare AR}\\
\hline
\endhead

\hline
\multicolumn{8}{r}{Continued on next page}\\
\endfoot

\hline
\endlastfoot

04-10-2022 &
\flaretimes{12:58:05}{13:22:55}{14:57:05} &
C9 &
\bursttimes{13:07:00}{14:34:00} &
SVI & 25--180 & N18W79 & 13110\\
\hline

23-09-2022 &
\flaretimes{13:34:55}{14:49:15}{15:16:45} &
C3 &
\bursttimes{13:50:00}{14:32:00} &
SVI & 75--180 & N10W18 & 13109\\
\hline

08-09-2021 &
\flaretimes{00:00:55}{00:10:35}{01:09:35} &
C1 &
\bursttimes{00:06:00}{00:27:00} &
PAL & 25--72 & N24W38 & 12864\\
\hline

19-04-2021 &
\flaretimes{23:32:15}{23:41:25}{23:50:45} &
C8 &
\bursttimes{23:48:00}{23:59:00} &
PAL & 25--178 & S24E25 & 12816\\
\hline

27-08-2022 &
\flaretimes{02:00:05}{02:30:15}{03:46:45} &
M2 &
\bursttimes{02:12:00}{03:04:00} &
LEA & 25--180 & S28W71 & 13088\\
\hline

25-03-2022 &
\flaretimes{05:09:55}{05:25:55}{06:30:35} &
M1 &
\bursttimes{05:21:00}{05:43:00} &
LEA & 75--180 & N19W18 & 12973\\
\hline

28-10-2021 &
\flaretimes{15:20:15}{15:31:15}{15:38:05} &
M4 &
\bursttimes{15:32:00}{17:09:00} &
SAG & 25--180 & S26W07 & 12887\\
\hline

\end{longtable}
\endgroup    

\begin{acks}
{\it AK acknowledges the ANRF Prime Minister Early Career Research Grant (PM ECRG) program. We acknowledge the use of data from the Solar X-ray Monitor (XSM) on board the Chandrayaan-2 mission of the Indian Space Research Organisation (ISRO), archived at the Indian Space Science Data Centre (ISSDC). XSM was developed by the Physical Research Laboratory (PRL) with support from various ISRO centers.  We also acknowledge data from the National Oceanic and Atmospheric Administration - Space Weather Prediction Center (NOAA SWPC), Radio Solar Telescope Network (RSTN) - Learmonth observatory, Australia, Sagmore Hill Observatory,  Hamilton, Massachusetts, San Vito Observatory, Italy, and Palehua Observatory, Hawaii. CME data from SOHO LASCO, CDAWeb NASA. The authors thank Dr. Mithun N. P. S. for providing the XSM data for one of the events analysed in this study.}
\end{acks}


\begin{ethics}
\begin{conflict}
The authors declare that they have no conflicts of interest.
\end{conflict}
\end{ethics}
  
\bibliographystyle{spr-mp-sola}
\bibliography{References}

\IfFileExists{\jobname.bbl}{} {\typeout{}
\typeout{****************************************************}
\typeout{****************************************************}
\typeout{** Please run "bibtex \jobname" to obtain} \typeout{**
the bibliography and then re-run LaTeX} \typeout{** twice to fix
the references !}
\typeout{****************************************************}
\typeout{****************************************************}
\typeout{}}

\end{document}